\documentclass[aps,prl,reprint,superscriptaddress,nofootinbib,longbibliography,nobalancelastpage]{revtex4-2}

\usepackage[english]{babel}
\renewcommand{\selectlanguage}[1]{}
\usepackage{booktabs,makecell}
\usepackage{graphicx}
\usepackage{xcolor}
\usepackage{dcolumn}
\usepackage{bm}
\usepackage{amsmath}
\usepackage{upgreek}
\usepackage[colorlinks,linkcolor=red,citecolor=blue,urlcolor=red]{hyperref}
\usepackage[utf8]{inputenc}
\usepackage[T1]{fontenc}
\usepackage{mathptmx}
\usepackage{ulem}
\usepackage[colorinlistoftodos]{todonotes}
\usepackage[mathlines]{lineno}
\renewcommand{\t}[1]{\mathrm{#1}}

\begin{document}
	
	\title{Feedback cooling of an ultrahigh-Q torsion oscillator to \textcolor{black}{1700} phonons}
	
	\author{B. E. Carter}
	\affiliation{Wyant College of Optical Sciences, University of Arizona, Tucson, AZ 85721, USA}
	
	\author{A. D. Hyatt}
	%\email{jon.pratt@nist.gov}
		\affiliation{Wyant College of Optical Sciences, University of Arizona, Tucson, AZ 85721, USA}
	
	\author{D. Allepuz-Requena}
	\affiliation{Wyant College of Optical Sciences, University of Arizona, Tucson, AZ 85721, USA}
	
	% \author{A. R. Agrawal}
	% \affiliation{Wyant College of Optical Sciences, University of Arizona, Tucson, AZ 85721, USA}
	
	% \author{S. Schlamminger}%
	% \affiliation{National Institute of Standards and Technology, 100 Bureau Drive, Gaithersburg, MD 20899}
	
	% \author{C. M. Pluchar}
	% \affiliation{Wyant College of Optical Sciences, University of Arizona, Tucson, AZ 85721, USA}

    	\author{M. D. Chowdhury}
	%\email{jon.pratt@nist.gov}
		\affiliation{Wyant College of Optical Sciences, University of Arizona, Tucson, AZ 85721, USA}
	
	\author{D. J. Wilson}
	\email{dalziel@arizona.edu}
	\affiliation{Wyant College of Optical Sciences, University of Arizona, Tucson, AZ 85721, USA}
	
	\date{\today}
	\begin{abstract}

        Ultralow-loss torsion oscillators have emerged as a promising platform for quantum optomechanics. A key challenge is to combine their high coherence with quantum-limited angular displacement measurements to prepare a torsion oscillator near its motional ground state.  Here we report radiation pressure feedback cooling of the 71 kHz, $Q = 1.2\times 10^8$ torsion mode of a Si$_3$N$_4$ nanoribbon from room temperature to 1700 phonons using a shot-noise-limited optical lever measurement. % with an imprecision of $10^{-11}\t{rad/\sqrt{Hz}}$.  
        We also introduce a method to reduce clamping loss and enhance the mechanical free-spectral range using photothermal strain. Our results suggest that ground-state cooling could be achieved with realistic modifications to the ribbon dimensions and cryogenic precooling.
        
	\end{abstract}
	
	\maketitle
		Torsional oscillators have emerged as a promising platform for next-generation optomechanics experiments.  Leveraging advances in low-loss suspensions \cite{catano2020high,pratt2023nanoscale,sawada2026nanohertz} and quantum-limited angular displacement measurements \cite{hao2024back,shin2025active,pluchar2025quantum,agafonova2024zigzag}, a new class of micro- to milligram-scale torsion oscillators has been proposed to explore subjects such as the quantum nature of gravity \cite{agafonova2024laser,komori2020attonewton,westphal2021measurement,manley2026nanofabricated},  fifth-forces \cite{manley2024microscale}, and ultralight dark matter searches \cite{condos2025ultralow}.  Nanoscale dissipation dilution effects have also enabled the engineering of ultrahigh $Q$ torsional nanomechanical oscillators \cite{pratt2023nanoscale, hyatt2026ultrahigh}, motivating chipscale sensors \cite{condos2025ultralow} and the study of radiation pressure quantum noise \cite{hao2024back,pluchar2025imaging}.

\begin{figure}[t!]
\vspace{-1mm}
\includegraphics[width=0.985\columnwidth]{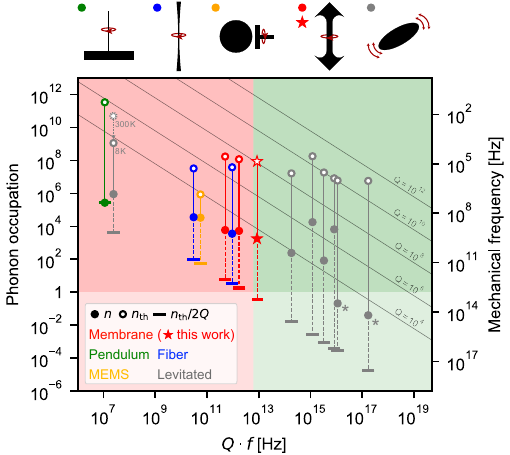}
    %     \caption{\textbf{Laser cooling of torsion oscillators.} Compilation of laser cooled torsion oscillators including membranes \cite{shin2025active,pluchar2025quantum}, pendula \cite{agafonova2024laser}, tapered fibers, micro-electromechanical systems (MEMS) \cite{kim2017magnetic}, and levitated systems \cite{van_der_laan_sub-kelvin_2021,pontin_simultaneous_2023,kamba_nanoscale_2023,gao_feedback_2024,dania_high-purity_2025,troyer_quantum_2026}.  Circles, disks, and horizontal bars correspond to initial, final, and $Q$-limited phonon occupation, respectively.}
    % \caption{\textbf{Cooling of torsion oscillators.} Compilation of feedback and sideband-cooled ($*$) torsion oscillators including membranes \cite{shin2025active,pluchar2025quantum}, pendula \cite{agafonova2024laser}, tapered fibers \cite{su2023optomechanical,tebbenjohanns2023feedback}, micro-electromechanical systems (MEMS) \cite{kim2017magnetic}, and levitated systems \cite{van_der_laan_sub-kelvin_2021,pontin_simultaneous_2023,kamba_nanoscale_2023,gao_feedback_2024,dania_high-purity_2025,troyer_quantum_2026,marchese2026magnetic}.  Circles, disks, and bars correspond to initial $n_\t{th}= k_BT/\hbar\Omega_\t{m}$, final $n$, and $Q$-limited $n_\t{th}/2Q$ phonon occupation, respectively. $T = 300\,\t{K}$ unless noted.}
        \caption{\textbf{Cooling of torsion oscillators.} Compilation of feedback and sideband-cooled ($*$) torsion oscillators including membranes \cite{shin2025active,pluchar2025quantum}, pendula \cite{agafonova2024laser}, tapered fibers \cite{su2023optomechanical,tebbenjohanns2023feedback}, micro-electromechanical systems (MEMS) \cite{kim2017magnetic}, and levitated systems \cite{van_der_laan_sub-kelvin_2021,pontin_simultaneous_2023,kamba_nanoscale_2023,gao_feedback_2024,dania_high-purity_2025,troyer_quantum_2026,marchese2026magnetic}.  Circles, disks, and bars correspond to initial, final, and $Q$-limited phonon occupation, respectively. Circles map to frequency assuming $300\,\t{K}$.}
  		 \label{fig:1}
		\vspace{-4mm}
	\end{figure}

	\textcolor{black}{Looking forward, an outstanding challenge} is to prepare a macroscopic torsion oscillator near its motional ground state.  %While both cavity- \cite{dania2023ultra,troyer2026quantum} and measurement-based feedback have been used to ground-state cool optically levitated nanorotors, the size and symmetry of tethered torsion oscillators pose unique challenges. 
    Feedback cooling of torsion oscillators has been demonstrated over nearly ten orders of magnitude in mechanical frequency and a similar mass range (Fig. \ref{fig:1}).
	At the low-frequency, high mass extreme, Agafonova \textit{et. al.}~\cite{agafonova2024laser} recently used feedback of an optical lever (OL) measurement to laser cool a 1 mg, 18 Hz, $Q\sim 10^5$ torsion pendulum from room temperature to 240 $\mu$K, corresponding to phonon occupation of $n = 2.8\times10^5$.  At the opposite extreme, Shin~\cite{shin2025active} and Pluchar~\cite{pluchar2025quantum} used feedback of an OL measurement to laser cool a 10 ng, $50$ kHz, $Q\sim10^7$ Si$_3$N$_4$ torsion nanoribbon to 10 mK ($n\approx5\times 10^3$). 
	To date, however, no feedback-cooling experiment on a suspended torsion oscillator has met either the coherence or imprecision requirements for ground state cooling, corresponding to a $Q$ factor exceeding the thermal bath occupation $n_\t{th} = k_B T/\hbar\Omega_\t{m}$
	\begin{equation}
		Q \gtrsim \frac{k_B T}{\hbar\Omega_\t{m}} \approx  6\cdot 10^{7}\left(\frac{T}{300\,\t{K}}\right)\left(\frac{100\,\t{kHz}}{\Omega_\t{m}/2\pi}\right)
	\end{equation}
	and a displacement imprecision at least a factor of $2n_\t{th}$ below the peak zero-point spectral density $S_\theta^\t{ZP} = 2\hbar Q/(I\Omega_\t{m}^2)$ 
	\begin{subequations}\begin{align}
		S_\theta^\t{imp} \le \frac{\hbar^2 Q}{ I \Omega_\t{m} k_B T}&\approx \left(2\times10^{-14}\t{\frac{rad}{\sqrt{Hz}}}\right)^2\left(\frac{Q}{10^8}\right)\\
		&\hspace{-10mm}\times\left(\frac{100\,\t{kHz}}{\Omega_\t{m}/2\pi}\right)\left(\frac{10^{-18}\,\t{kg\,m^2}}{I}\right)\left(\frac{300\,\t{K}}{T}\right),
	\end{align}\end{subequations}
where $\Omega_\t{m}$, $I$, and $T$ are the frequency, moment of inertia, and bath temperature of the oscillator, respectively.  

Here we report progress towards ground state preparation of a macroscopic torsion oscillator by feedback cooling a quantum-coherent nanomechanical torsion oscillator from room temperature to 1700 phonons.  Specifically, we study the 71 kHz, \textcolor{black}{$Q = 1.2\times 10^8 =1.4n_\t{th}$} torsion mode of a centimeter-scale Si$_3$N$_4$ nanoribbon designed using Bayesian optimization \cite{hyatt2026ultrahigh}.  We use the high power handling of the nanoribbon to (1) realize a shot-noise-limited OL measurement \cite{hao2024back,shin2025active,pluchar2025quantum} with an imprecision 20 dB below the oscillator's zero-point motion ($S_\theta^\t{zp}\approx 4\times 10^{-20}\,\t{rad}^2/\t{Hz}$) and (2) spectrally decouple the oscillator from parasitic structural modes using photothermal strain \cite{jockel2011spectroscopy}, suppressing clamping loss and increasing the mechanical free-spectral range. We conclude by considering changes to the device dimensions and cryogenic precooling necessary to reach the ground state.

        \begin{figure*}[ht!]
        \vspace{0mm}
\includegraphics[width=1.9\columnwidth]{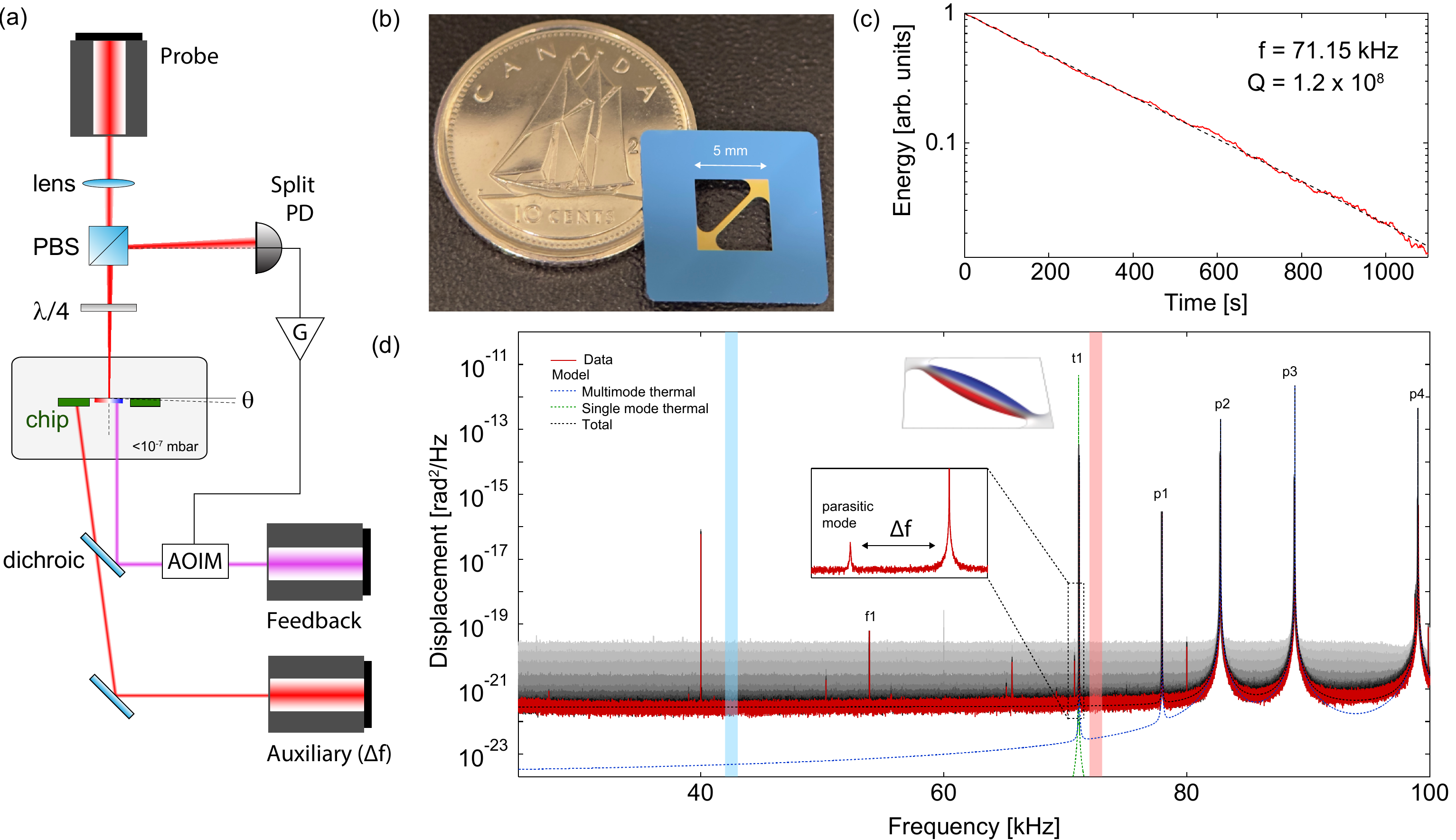}	\caption{\textbf{Experimental setup and device characterization.} (a) Overview of experimental setup: the torsion nanoribbon is housed in a vacuum chamber and probed with an 850 nm optical lever (OL). An auxialiary high-intensity 850 nm laser is used for photothermal frequency tuning.   Feedback cooling is performed with an acousto-opically intesity-modulated He-Ne laser.  (b) Photograph of Si$_3$N$_4$ nanoribbon device.  (c)  Mechanical ringdown measurement. (d) Broadband OL measurements for different probe powers using a 100 mW auxiliary beam as shown in Fig. \ref{fig:3}.  The first six flexural (f), torsion (t), and potato-chip (p) modes are labeled.  Insets are simulated modeshapes for the fundamental flexural (f1) and torsion (t1) mode.  Dashed lines are thermal noise models.  Vertical bands indicate noise floor intervals studied in Fig. \ref{fig:3}.}
        \label{fig:2}
		\vspace{-2mm}
	\end{figure*}

 \textit{Quantum coherence through torsional dissipation dilution- } 
 Strain-induced dissipation dilution provides a powerful means to enhance coherence in tethered mechanical oscillators \cite{engelsen2024ultrahigh}. In our device, a Si$_3$N$_4$ nanoribbon (length $L$, width $w\lesssim L$, and thickness $h\ll w$), tensile prestress gives rise to an enhanced torsion mode $Q$ and $Qf$ scaling as \cite{pratt2023nanoscale}
 \begin{subequations}\label{eq:3}\begin{align}
    Q &\approx Q_0 \frac{k_\sigma}{k_E}\propto  Q_0\frac{\sigma}{E}\frac{w^2}{h^2}\\
    %\left(1+\beta\sqrt{\tfrac{3\sigma}{4E}}\tfrac{w^2}{hL}\right)^{-1}\\ %\le \frac{Q_0}{\beta}\sqrt{\frac{3\sigma}{E}}\frac{L}{h}\\
       Qf & \approx Q_0 \frac{k_\sigma^{3/2}}{k_E\sqrt{I}}\propto Q_0 \frac{\sigma^{3/2}}{E\sqrt{\rho}}\frac{1}{L}\frac{w^2}{h^2} %\approx Q_0 \frac{\sigma^{3/2}}{4E\sqrt{\rho}}\frac{1}{L}\frac{w^2}{h^2}\left(1+\beta\sqrt{\tfrac{3\sigma}{4E}}\tfrac{w^2}{hL}\right)^{-1}
\end{align}\end{subequations}

\noindent where $k_\sigma$ is the modal stiffness to tensile stress $\sigma$, $k_E$ is the stiffness due to the elastic modulus $E$, $I = \rho h w^3L/24$ is the modal moment of inertia \cite{SI}, and $Q_0$ is the intrinsic $Q$ of the ribbon material.  These scalings assume that the curvature of the ribbon near the clamps is negligible, which depends sensitively on fillet geometry \cite{pratt2023nanoscale}. Using Bayesian optimization  \cite{hyatt2026ultrahigh}, we engineer a $L = 7$ mm, $w = 400\,\mu\t{m}$, $h = 90$ nm nanoribbon supporting a $f = 71$ kHz torsion mode with \textcolor{black}{$Q = 1.2\times 10^8$} at room temperature. A typical ringdown used to measure $Q$ is shown in Fig. \ref{fig:2}c (see \cite{SI} for details).

        \begin{figure*}[ht!]
\includegraphics[width=1.9\columnwidth]{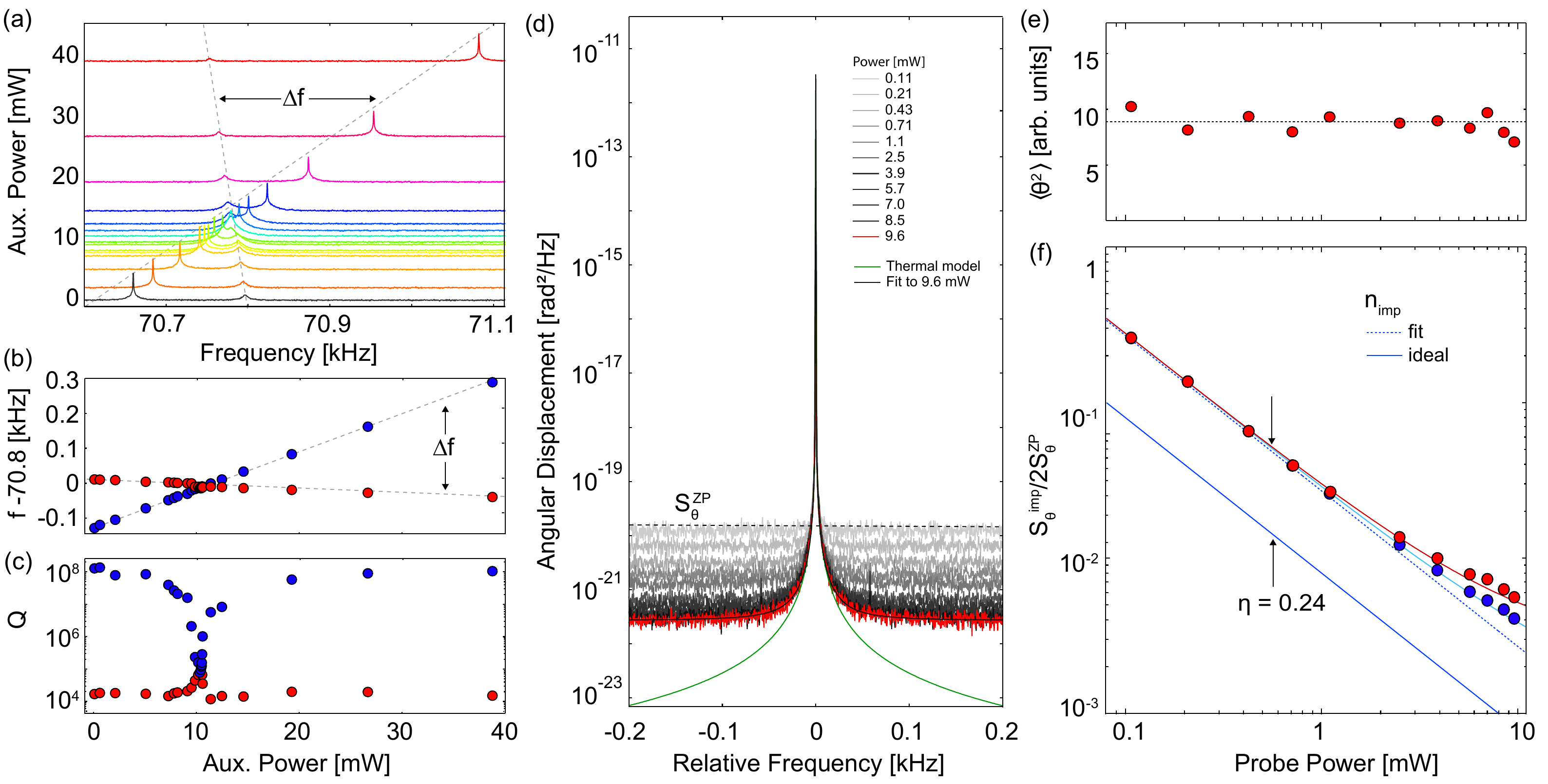}
		\caption{\textbf{Photothermal mode isolation enabling high signal-to-noise optical lever measurements.} (a) Optical lever (OL) measurement near fundamental torsion resonance versus auxialiary laser power.  (b) Frequency shift $\Delta f$ and (c) quality factor $Q$ of torsion mode (blue) and nearby parasitic mode (red) versus auxiliary laser power. (d) Apparent angular displacement spectrum $S_\theta(\Omega)$ of fundamental torsion mode for different probe powers.  (e) Displacement variance versus probe power. (f) Phonon equivalent imprecision $n_\t{imp} = S_\theta^\t{imp}/2S_\theta^\t{ZP}$ versus probe power inferred from near resonant fit (red) and far-off-resonant noise floor (blue), corresponding to red and blue bands in Fig. \ref{fig:2}d, respectively.}
        \label{fig:3}
		\vspace{-2mm}
	\end{figure*}

\textit{Quantum-limited optical lever measurements-} Optical lever measurements are robust to laser noise and can enable ultra-precise, quantum-efficient measurements of angular displacement $\theta$ when configured to minimize the diffraction angle $\theta_\t{D} = \lambda/(\pi w_0)$---or equivalently, maximize the radiation pressure backaction torque $S^\t{BA}_\tau = 8N\hbar^2/\theta_D^2$---of the laser beam reflected off of the rotating surface, viz. \cite{pluchar2025imaging,pluchar2025quantum,hao2024back,shin2025active}
\begin{equation}\label{eq:4}
    S_\theta^\t{imp} = \frac{\hbar^2}{\eta S_\tau^\t{BA}} = \frac{\theta_\t{D}^2}{8\eta N} = \frac{2}{\eta N}\left(\frac{\lambda}{4\pi w_0}\right)^2
\end{equation}
where $N$ ($P = N h c/\lambda$) is the reflected photon flux (power), $\lambda$ and $w_0$ are the laser wavelength and spot size, respectively, and $\eta\le1$ is the measurement quantum efficiency. For a split photodetector, the maximum measurement efficiency is $\eta=2/\pi$, owing to imperfect spatial-mode discrimination \cite{pluchar2025quantum}.%\color{blue} For a split photodetector, the quantum efficiency can be further characterized as $\eta = \eta_\t{d}\eta_\t{SD}$; where $\eta_\t{d}$ is the detector quantum efficiency and $\eta_\t{SD}=2/\pi$ quantifies the detector's (in)ability to distinguish between the $\t{HG}_{00}$ and $\t{HG}_{10}$ spatial modes \cite{pluchar2025quantum}. \color{black}

For our system, the complementary scaling of $S_\theta^\t{imp}$ (Eq. \ref{eq:4}) and $Q$ (Eq. \ref{eq:3}a) allows us to minimize the phonon-equivalent measurement imprecision for the fundamental torsion mode
% \begin{equation}
% n_\t{imp} = \frac{S_\theta^\t{imp}}{2 S_\theta^\t{ZP}} \propto 
% \frac{h^3}{w}
% \frac{\lambda^2}{N}\frac{E}{Q_0}\sqrt{\frac{\rho}{\sigma}}\frac{w^2}{w_0^2},
% \end{equation}
\begin{equation}
n_\t{imp} = \frac{S_\theta^\t{imp}}{2 S_\theta^\t{ZP}} \propto 
\frac{\lambda^2}{\hbar N}\frac{E}{Q_0}\frac{h^3w}{Lw_0^2},
\end{equation}
by maximizing the nanoribbon width $w$ while illuminating with an aperture-filling laser beam $2w_0\approx w$. 

An overview of our OL apparatus is shown Fig. \ref{fig:2}a. Light from a $\lambda\approx 850$ nm Ti-Sapphire laser is focused on the nanoribbon (housed in a vacuum chamber at $\sim 10^{-8}\,\t{mbar}$ to minimize gas damping) and the reflected field is monitored in the far-field using a custom high-speed split photodetector \cite{SI}. As discussed in \cite{pluchar2025quantum}, the laser spot size is limited to $w_0\approx 60\;\mu\t{m}$ to compensate for the effective ribbon curvature.  A broadband photocurrent spectrum with $P \approx 10\,\t{mW}$ is shown in Fig. \ref{fig:2}d, exhibiting multiple thermal noise peaks at frequencies consistent with finite element simulation of the nanoribbon vibrational modes \cite{pluchar2025quantum}. The spectrum is calibrated in angular displacement units by bootstrapping the wings of the fundamental torsion mode peak to the thermal noise model
\begin{equation}\label{eq:6}
S_\theta(\Omega)\approx2S_\theta^\t{ZP}\left(n_\t{imp}+ \frac{n_\t{th}}{1+4(\Omega-\Omega_\t{m})^2/\Gamma_\t{m}^2}\right)
\end{equation} 
where $\Gamma_\t{m}=\Omega_\t{m}/Q$ is the mechanical damping rate and $S_\theta^\t{ZP}=(0.21\,\t{nrad/\sqrt{Hz}})^2$ is the estimated zero-point spectral density using simulated moment of inertia $I = 2.8\times 10^{-18}\;\t{kg\,m^2}$ \cite{SI}. (Note that the value of $I$ does affect estimates of $n_\t{imp}$).

\textit{Photothermal mode isolation and measurement optimization -} Ground-state cooling requires strong, efficient displacement measurements that minimize the product of the imprecision and total force noise \cite{wilson2015measurement,rossi2018measurement}
\begin{equation}
    n_\t{imp}(n_\t{th}+n_\t{BA})\ge\frac{1}{16\eta}(1+C_\t{q}^{-1})%\equiv n_\t{imp}n_\t{tot}
\end{equation} 
where $n_\t{BA} = S_\theta^\t{BA}/2S_\theta^\t{ZP}$ is the phonon-equivalent backaction and $C_\t{q}=n_\t{BA}/n_\t{th}$ is the measurement quantum cooperativity.  In practice, this requires mitigating photothermal heating and technical noise while increasing the optical power. 

In our experiment, the low absorption \cite{land2024sub} and high conductance of the Si$_3$N$_4$ nanoribbon enable OL measurements with reflected powers as high as 10 mW, corresponding to $C_\t{q}\sim 10^{-6}$, without discernable photothermal heating.  At high probe powers, however, nearby parasitic vibrational modes become an important limitation, restricting the mechanical free spectral range and potentially increasing mechanical loss through resonant mode coupling \cite{jockel2011spectroscopy}. Both effects are well-established for room-temperature quantum optomechanics with tethered mechanical resonators~\cite{jockel2011spectroscopy,zhao2012suppression,de2022mechanical}.

To mitigate the influence of parasitic modes, we leverage the high power handling of the nanoribbon and the observation that the frequency of parasitic modes---possibly of the device chip \cite{de2022mechanical}---respond differently to photothermal strain \cite{jockel2011spectroscopy,land2024sub}.  As shown in Fig. \ref{fig:3}a, we photothermally tune the relative frequency $\Delta f$ of the torsion mode and a nearby $Q\sim 10^4$ parasitic mode by irradiating the chip with an auxiliary 850 nm laser beam (Fig. \ref{fig:2}a) with power as high as $P_\t{aux}\approx40$ mW.  At intermediate powers, we observe a modal crossing ($\Delta f = 0$) and large drop in torsion mode $Q$, consistent with resonant coupling loss \cite{jockel2011spectroscopy,de2022mechanical}.  At higher powers, the large differential sensitivity $\partial\Delta f/\partial P_\t{aux}\approx 15\,\t{Hz/mW}$ enables us to increase the free-spectral range to $\Delta f\approx 350$ Hz and return the torsion mode $Q$ to its nominal value \textcolor{black}{$Q = 1.2\times 10^8$}.

Optical lever measurements with a photothermally widened free-spectral range are shown in Fig. \ref{fig:3}d, using $P_\t{aux}\approx 40$ mW and varying probe power $P$. At low powers, the noise floor exibits shot-noise scaling $S_\theta^\t{imp}\propto P^{-1}$ with an apparent quantum efficiency of $\eta=0.24$ (37$\%$ of ideal for a split photodetector).  At high power, limited to $P = 10$ mW by the power handling of the photodetector, the noise reaches a minimum of {$S_\theta^\t{imp} \approx (2\times 10^{-11}\,\t{rad/\sqrt{Hz}})^2$}, corresponding to phonon-equivalent imprecision of $n_\t{imp} = 0.006$.  Far below resonance (blue band in Fig. \ref{fig:2}d), the noise falls to a minimum of $n_\t{imp}=0.004$.  The broadband spectrum shown in Fig. \ref{fig:2}d suggests that this descrepancy may be due to off-resonant, multimode thermal noise, as observed in \cite{pluchar2025quantum} for a similar device.%\textcolor{red}{The extraneous noise appears to be maximum when the SPD is balanced}, suggesting it may originate from lateral beam jitter \cite{shin2025active} (see Methods).

\textit{Feedback cooling using radiation pressure torque.}  Feedback cooling of a torsion oscillator typically involves applying an external torque proportional to the measured angular velocity.  The back-action torque accompanying an angular displacement measurement provides a natural feedback channel, for example the radiation pressure torque produced by modulating the position of the OL beam \cite{hao2024back,pluchar2025quantum}. For torsion pendula, a simpler strategy involves intensity-modulating an auxiliary laser beam positioned away from the torsion axis~\cite{shin2025active,agafonova2024laser}.

\begin{figure}[t!]
	%	\vspace{-2.5mm}
%\includegraphics[width=1\columnwidth]%{Figures/Fig4f_small.pdf}
\includegraphics[width=1\columnwidth]{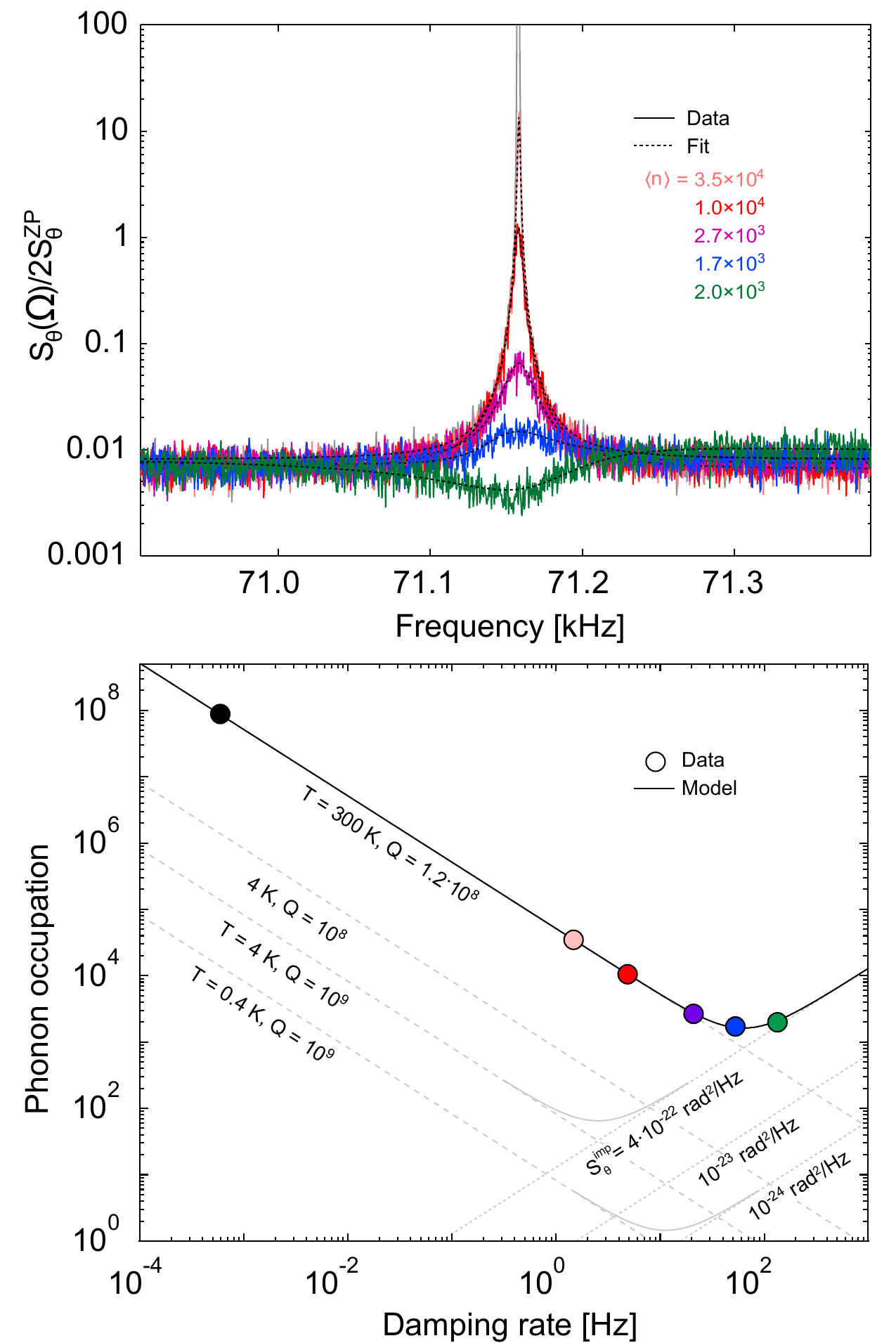}

		\caption{\textbf{Feedback cooling results.} (a) Diplacement spectrum of fundamental torsion mode for different feedback gain settings, fit to the in-loop model in Eq. 10.  (b) Inferred phonon occupation $\langle n \rangle$ versus fitted damping rate $\Gamma_\t{m}$, compared to model given by Eq. 11.  Gray curves are projections for scenarios in which torsion mode parameters $\Omega_\t{m}$ and $I$ are fixed and $Q$, $T$, and $S_\theta^\t{imp}$ are changed. }
		\label{fig:4}
		\vspace{-2mm}
	\end{figure}

As illustrated in Fig. \ref{fig:2}a, we cool the nanoribbon by applying narrowband derivative feedback to the intensity of an auxiliary He-Ne laser focused $\sim 100\;\mu\t{m}$ from the ribbon midpoint.  The control signal is derived by passing the OL photocurrent through a pre-amplifier and a digital bandpass filter (Red Pitaya), yielding a feedback torque of the form 
\begin{equation}
\tau_\t{fb}(\Omega) = G(\Omega)\theta(\Omega) %= -iG(\Omega)\dot{\theta}(\Omega)/\Omega
\end{equation}
where $G(\Omega)$ is the open-loop feedback transfer function and $\Gamma_\t{fb}  =\t{Im}[G(\Omega_\t{m})]/(I\Omega_\t{m})$ is the feedback damping rate.  
In practice $G(\Omega_\t{m}\pm\Delta\Omega) \approx iG_0e^{-i\phi}$ with over a bandwidth $\Delta \Omega\ll\Omega_\t{m}$, so the feedback can be approximated as derivative 
\begin{equation}
\tau_\t{fb}(t)\approx-I\Gamma_\t{fb}\dot{\theta}(t)
\end{equation}
for damping rates $\Gamma_\t{fb}\le \Delta \Omega$ and small phase error $|\phi| \ll 1$. The resulting in-loop displacement noise spectrum, including the feedback-induced frequency shift, takes the form 
\begin{equation}\label{eq:10}
\frac{S_\theta(\Omega)}{2 S_\theta^\t{ZP}}\approx \frac{\Gamma_\t{m,0}^2(n_\t{th}+n_\t{BA}+n_\t{imp})+ 4(\Omega-\Omega_\t{m})^2n_\t{imp}}{\Gamma_\t{m}^2+4(\Omega-\Omega_\t{m})^2+4\Gamma_\t{m}(\Omega-\Omega_\t{m})\tan\phi}
\end{equation} 
where $\Gamma_\t{m}=\Gamma_\t{m,0}+\Gamma_\t{fb}$ is the closed loop damping rate, and 
\begin{equation}\label{eq:11}
\langle n\rangle \approx \frac{\Gamma_\t{m}^0}{\Gamma_\t{m}}(n_\t{th}+n_\t{BA}) + \frac{\Gamma_\t{m}}{\Gamma_\t{m}^0}n_\t{imp}\ge 2\sqrt{(n_\t{th}+n_\t{BA})n_\t{imp}}
\end{equation}
is the closed loop mode occupation assuming $\Gamma_\t{fb}\gg \Gamma_\t{m,0}$.

Feedback cooling of the nanoribbon with a 10 mW OL measurement---the lowest imprecision in Fig. \ref{fig:3}---is shown in Fig. \ref{fig:4}, using a 3 dB feedback bandwidth of $\Delta \Omega \approx 2\pi\times 600\,\t{Hz}$ and variable gain magnitude $G_0$.  The mode occupation $\langle n\rangle$ is inferred by fitting displacement spectra to Eq. \ref{eq:10} (which accounts for noise ``squashing" $S_\theta(\Omega_\t{m})<S_\theta^\t{imp}$ at sufficiently high gain) 
and using Eq. \ref{eq:11} to obtain $\langle n \rangle=(n(\Omega_\t{m})+n_\t{imp})\Gamma_\t{m}/\Gamma_\t{0}$, where $n(\Omega_\t{m}) = S_\theta(\Omega_\t{m})/2S_\theta^\t{ZP}$ is the phonon-equivalent resonant spectral density. % %$\Gamma_\t{m}/\Gamma_\t{m,0}\gtrsim \sqrt{(n_\t{th}+n_\t{BA})/n_\t{imp}}$ 
%(corresponding to modal heating in an out-of-loop measurement \cite{poggio2007feedback}). 
We infer occupations as low as $\langle n\rangle\approx 1.7\times10^3$ at $\Gamma_\t{m} = 2\pi\times53\,\t{Hz}$, in quantitative agreement with the phonon-equivalent imprecision in Fig.~\ref{fig:3}f.

\textit{Summary and outlook - } In summary, we have demonstrated cold-damping of a $Q\approx 1.2\times 10^8$, $f\approx 71$ kHz nanomechanical torsion oscillator from room temperature $\left(\langle n \rangle \approx 8.8\times 10^7\right)$ to $\langle n\rangle\approx1.7\times10^3$ phonons using radiation pressure feedback of an optical lever measurement with an imprecision 20 dB below the peak zero-point spectral density. 
In contrast to previous work on mechanically-suspended torsion oscillators (Fig. \ref{fig:1}), the $Q$-$f$ product of our oscillator---the fundamental torsion mode of a Bayesian-optimized Si$_3$N$_4$ nanoribbon \cite{hyatt2026ultrahigh}, assisted with photothermal strain tuning to suppress parasitic mode coupling---meets the thermal coherence condition for ground state cooling $Q\cdot\Omega_{m}\gtrsim k_B T/\hbar$, leaving measurement imprecision as the principal remaining obstacle (Eq. 2).

Looking forward, our results suggest that cold-damping to
$\langle n \rangle <100$ is achievable through cryogenic precooling
and further improvements in mechanical coherence (Fig. \ref{fig:4}b). For example,
extrapolation to a $L\sim 1\;\t{cm}$, $h\sim 10\,\t{nm}$ Si$_3$N$_4$ nanoribbon with
$Q\approx 10^9$ at 4 K predicts $\langle n\rangle\approx 50$,
a regime suitable for observing motional sideband
asymmetry \cite{sudhir2017appearance}. Further improvements in
$Q$ may be enabled by thermal annealing to reduce intrinsic material loss \cite{cavalleri2026reduction}. Finally, measurement imprecision in our experiment
is presently limited by ribbon curvature, which restricts the
laser spot radius to 60 $\mu$m. Notably, angular
sensitivities near $10^{-12}$ rad/$\sqrt{\mathrm{Hz}}$ have
recently been demonstrated on a $h\sim400\;\t{nm}$, $Q\sim10^7$ nanoribbon using mirrored optical-lever detection
\cite{shin2025active}. Combining this capability with $Q\sim 10^9$ and $T\sim 1\;{K}$ cryogenic precooling suggests a path to
ground-state cooling without an optical cavity.

\section*{Acknowledgements}
The authors thank Morgan Choi for helpful discussions and experimental assistance. This work was supported by the National Science Foundation (NSF), award no. 2209473 and by the Office of Naval Research MURI, award no. N000142612102. B.E.C. and D.A.R. acknowledge additional support from the Moore Foundation through the University of Arizona ASEMS STARS program and a postdoctoral fellowship, respectively. The reactive ion etcher used for this study was funded by an NSF MRI grant, no. 1725571. 
%\vspace{-4mm}
	
	\bibliography{ref}
\end{document}

%\preprint{APS/123-QED}

\title{Supplementary information for ``Feedback cooling of an ultrahigh-Q torsion oscillator to 1700 phonons''}
	\title{Feedback cooling of an ultrahigh-Q torsion oscillator to 1700 phonons}
	
	\author{B. E. Carter}
	\affiliation{Wyant College of Optical Sciences, University of Arizona, Tucson, AZ 85721, USA}
	
	\author{A. D. Hyatt}
	%\email{jon.pratt@nist.gov}
		\affiliation{Wyant College of Optical Sciences, University of Arizona, Tucson, AZ 85721, USA}
	
	\author{D. Allepuz-Requena}
	\affiliation{Wyant College of Optical Sciences, University of Arizona, Tucson, AZ 85721, USA}
	
	% \author{A. R. Agrawal}
	% \affiliation{Wyant College of Optical Sciences, University of Arizona, Tucson, AZ 85721, USA}
	
	% \author{S. Schlamminger}%
	% \affiliation{National Institute of Standards and Technology, 100 Bureau Drive, Gaithersburg, MD 20899}
	
	% \author{C. M. Pluchar}
	% \affiliation{Wyant College of Optical Sciences, University of Arizona, Tucson, AZ 85721, USA}
	
	\author{D. J. Wilson}
	%\email{dalziel@optics.arizona.edu}
	\affiliation{Wyant College of Optical Sciences, University of Arizona, Tucson, AZ 85721, USA}
	
\date{\today}% It is always \today, today,

\begin{abstract}
%SI abstract
\end{abstract}

\maketitle

\tableofcontents
\section{High-speed split photodetector}
\begin{figure}
%\vspace{-3mm}
    \centering
    \includegraphics[]{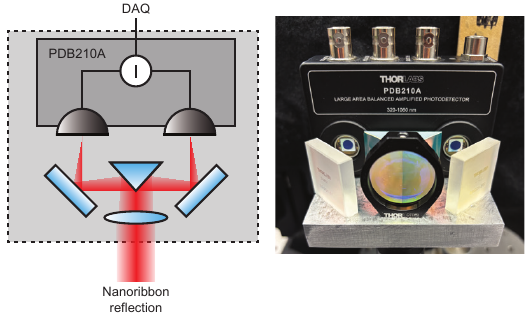}
    \caption{Custom high-speed split photodetector. Left: Sketch of the detector assembly. The beam reflected from the nanoribbon is focused by a biconvex lens and split by a knife-edge prism mirror. Each half is directed to a photodiode of a commercial balanced photodetector. The photocurrent is sent to a digitizer (DAQ). The assembly (dashed box) sits on a translation stage. Right: Photo the assembly. }
    \label{fig:S1}
\end{figure}
We realize a 1 MHz bandwidth split photodetector by means of a commercial balanced photodetector (Thorlabs PDB210A) and a knife-edge prism mirror~\cite{hao2024back}. As shown in Fig.~\ref{fig:S1}, the light reflected off the nanoribbon is focused with a 50 mm focal length lens. The converging beam is split by the knife-edge prism mirror, and two planar mirrors redirect light into each Si photodiode. The lens and photodetector are secured to a metal plate using screws, whereas the prism and mirrors have been glued. The plate is attached to a translation stage that allows the knife edge to be tuned.
\begin{figure}[b]
\vspace{-2mm}
    \centering
    \includegraphics[width=0.95\columnwidth]{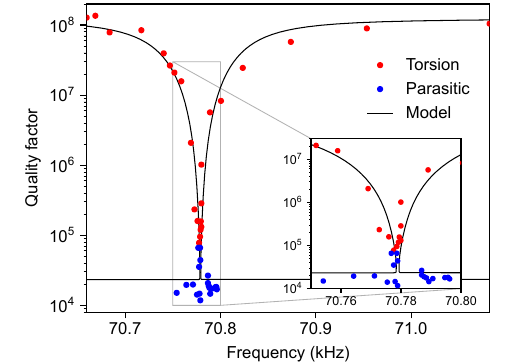}
    \caption{Degradation of the torsional mode quality factor due to hybridazation with a parasitic mode. The quality factor as a function of frequency is fit with a position-based coupling model. The data are the same as displayed in main text Fig.~3 (b) and (c).}
    \label{fig:S2}
    \vspace{-2mm}
\end{figure}

\section{Mode hybridazation model}
We observe hybridazation of the 71 kHz mode with a parasitic mode whose natural frequency can overlap for certain levels of photothermal heating. To explain the resulting degradation of quality factor of the torsional mode, we use a model (similar to that in \cite{de2022mechanical}) consisting of two mechanical modes with natural frequency $\Omega_1$ ($\Omega_2$), natural damping rate $\Gamma_1$ ($\Gamma_2$) and effective mass $m_1$ ($m_2$) that are coupled by a spring force $F_{12} = - k_{12} \left(x_1 - x_2\right)$ ($F_{21} = k_{12} \left(x_1 - x_2\right)$). This coupling would manifest itself as a force proportional to $\dot{x}_1-\dot{x}_2$. The equations of motion are the following:
\begin{align}
        \ddot{x}_1 + \Gamma_1\dot{x}_1 + \Omega_1^2 x_1 &= - \frac{k_{12}}{m_1} \left(x_1 - x_2\right)\\
                \ddot{x}_2 + \Gamma_2\dot{x}_2 + \Omega_2^2 x_2 &=  +\frac{k_{12}}{m_2} \left(x_1 - x_2\right),
\end{align}
which can be written in matrix form:
\begin{equation}
    \dv{}{t}\mqty(x_1 \\ \dot{x}_1 \\ x_2 \\ \dot{x}_2) = \mqty(0 & 1 & 0 & 0 \\ -\Omega_1^2 - g_{12} & -\Gamma_1 & g_{12} & 0 \\ 0 & 0 & 0 & 1 \\ g_{21} & 0 &  -\Omega_2^2 - g_{21} & -\Gamma_2) \mqty(x_1 \\ \dot{x}_1 \\ x_2 \\ \dot{x}_2),
    \label{eq:hybrid_matrix}
\end{equation}
where $g_{12} = k_{12}/m_1$ and $g_{21} = k_{12}/m_2$. The real and imaginary part of the eigenvalues are the damping rates $\Gamma_\pm$ and frequencies $\Omega_\pm$ of the hybridized modes. In Fig.~\ref{fig:S2}, we fit the data shown in the main text Fig.~3 (b) and (c) with the with the eigen-values of Eq.~\ref{eq:hybrid_matrix}. The fit qualitatevly explains the degradation of the torsional mode's $Q$ due to the coupling to the lower $Q$ parasitic mode.

\section{Measurement-based feedback cooling}
In this section, we derive the in-loop noise spectrum of a torsion resonator under measurement feedback cooling [Eqs. (10) and (11) in the main text]. We start with the dynamical equation for the torsional mode:
\begin{equation}
    I\ddot{\theta}(t) + I\Gamma_\t{m,0} \dot{\theta}(t) + I \Omega_\t{m}^2 \theta(t) = \tau_\t{th}(t) + \tau_\t{BA}(t) + \tau_\t{fb}(t),
    \label{eq:SI_dyn}
\end{equation}
the resonator is driven by the thermal torque $\tau_\t{th}$, the backaction torque $\tau_\t{BA}$ due to shot noise radiation pressure and the feedback torque $\tau_\t{fb}$. The feedback torque is derived from the apparent measured angular displacement $\theta+\theta_\t{imp}$ by applying an approximately constant-phase filter (see main text):
\begin{equation}
    \tau_\mathrm{fb}[\Omega] = G[\Omega]\left\lbrace\theta[\Omega]+\theta_\t{imp}[\Omega]\right\rbrace =  i G_0 e^{-i\phi} \left\lbrace\theta[\Omega]+\theta_\t{imp}[\Omega]\right\rbrace.
\end{equation}
Through solving Eq.~\ref{eq:SI_dyn} in the frequency domain, we obtain:
\begin{equation}
    \theta[\Omega] = \chi_\t{eff}(\Omega) \left\lbrace  \tau_\t{th}[\Omega] + \tau_\t{BA}[\Omega] + i G_0 e^{-i\phi}\theta_\t{imp}[\Omega]\right\rbrace,
    \label{eq:S_fourier_space}
\end{equation}
where the feedback torque has modified the natural mechanical susceptibility $\chi_\t{m}^{-1}(\Omega) = I\left(\Omega_\t{m}^2 -\Omega^2 -i\Gamma_\t{m,0} \Omega \right)$ to an effective susceptibility:
\begin{equation}
    \chi_\t{eff}^{-1} (\Omega) = \chi_\t{m}^{-1} - i G_0 e^{-i\phi} \approx I \Omega_m \left[2\left(\Omega_m-\Omega\right) -\Gamma_\t{m} \tan\phi - i \Gamma_\t{m} \right],
\end{equation}
where we have assumed a high-$Q$ oscillator with a total damping rate $\Gamma_\t{m} = \Gamma_\t{m,0} + \Gamma_\t{fb}$ dominated by the feedback damping rate $\Gamma_\t{fb}  =\t{Im}[G(\Omega_\t{m})]/(I\Omega_\t{m}) \gg \Gamma_\t{m,0}$. The noise spectrum of the apparent angular displacement $\theta+\theta_\t{imp}$, referred to as $S_\theta(\Omega)$ in the main text, can be obtained from Eq.~\ref{eq:S_fourier_space}:
\begin{equation}
    S_\theta(\Omega) = \left\vert \chi_\t{eff}(\Omega) \right\vert^2 \left[  S_\tau^\t{th}(\Omega) + S_\tau^\t{BA}(\Omega) + \left\vert \chi_\t{m}(\Omega) \right\vert^{-2} S_\theta^\t{imp}(\Omega)\right],
\end{equation}
under the assumption of $\tan^2 \phi \approx 0$.

\section{Ringdown measurements}

\begin{figure}[t]
%    \vspace{2.5mm}
    \centering
\includegraphics[width=0.97\columnwidth]{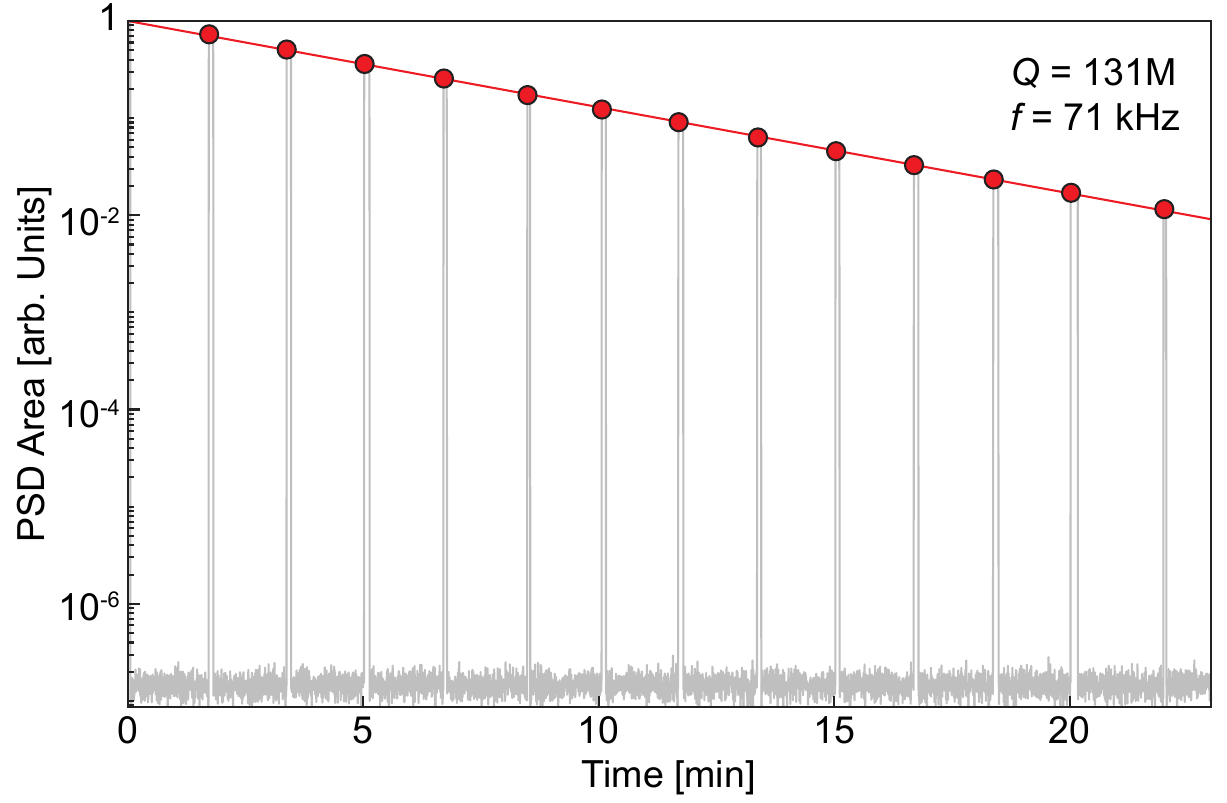}
    \caption{Stroboscopic $Q$ measurement of the fundamental torsion mode of the device in the main text. The red line represents an exponential fit to the peaks of each pulse, giving $Q=1.31\times10^9$.}
    \label{fig:S3}
\end{figure}

We infer the $Q$ of the torsional mode from energy ringdown measurements. In the main text, we found a natural $Q=1.2\times10^8$ from an exponential fit in Fig 2c. To verify that photothermal effects could be ignored in that measurement, we also characterized the mode using a stroboscopic probe; shown in Fig \ref{fig:S3}. \color{black}Before starting the measurement, we block the probe and allow the device to thermalize to the ambient environment for several minutes. \color{black}Ringdowns are initiated by gently tapping the side of the vacuum chamber. \color{black}We then periodically block and unblock the probe with a duty cycle of roughly 5\%. \color{black}Using this method, we find $Q=1.31\times10^8$---marginally higher than what was reported in the main text.

\section{Moment of Inertia Simulations}

Uncertainty in the torsion mode's moment of inertia $I$ impacts the estimation of the zero-point motion $S_\theta^\t{ZP}$ and absolute displacement senstivity $S_\theta^\t{imp}$. We simulate $I$ for a uniformly thin membrane defined over domain $A$ using Eq.~\ref{eq:S_MOI}: 
\begin{equation}\label{eq:S_MOI}
    I_{\t{eff},y} = \rho h \iint_A\frac{\phi(x,y)^2}{\max(d\phi/dx)^2}dA
\end{equation}

\noindent where $\phi(x,y)$ is the modal displacement field. In the limit where $L \gg w$, the first order torsional modeshape can be approximated as $\phi(x,y) \approx x\cos(\pi y/L)$ over a rectangular, $L\times w$ domain. In this regime, Eq.~\ref{eq:S_MOI} reduces to the analytical form
\begin{equation}\label{eq:S_MOI_ideal}
    I_{\t{eff},y} = \frac{\rho hLw^3}{24}% = \frac{1}{4}m_\t{eff}w^2
\end{equation}
used in the main text (see also  \cite{pratt2023nanoscale}).

%However, the large fillets and diagonal clamping condition of the device in the main text make Eq.~\ref{eq:S_MOI_ideal} invalid. Fig \ref{fig:S4} shows numerical evaluations of Eq.~\ref{eq:S_MOI} for various clamping conditions on top of Eq.~\ref{eq:S_MOI_ideal}. 

\begin{figure}[h]
    %\vspace{2.5mm}
    \centering
    \includegraphics[width=0.97\columnwidth]{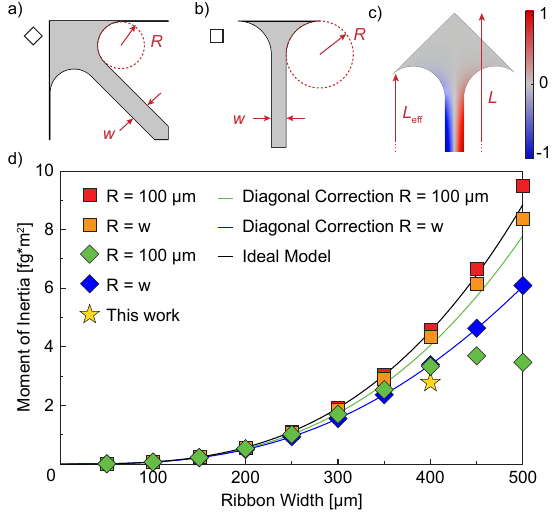}
    \caption{Moment of inertia versus ribbon width $w$ and fillet radius $R$ for different clamp geometries. (a,b) Diagonal and square geometries respectively. (c) Displacement field near the clamps for the first order torsion mode of a diagonal ribbon. (d) Simulated moment of inertia for various ribbon geometries. Points represent evaluations of Eq.~\ref{eq:S_MOI} in COMSOL Multiphysics. Lines are analytical models (ideal = Eq. \ref{eq:S_MOI_ideal}, diagonal correction = Eq. \ref{eq:S_MOI_diag}). The starred point denotes the device used in the main text, which has a fillet radius $R = 662\;\mu\t{m}$.}
    \label{fig:S4}
\end{figure}

Simulations of $I_{\t{eff},y}$ for different ribbon width $w$ and fillet geoemtries are shown in Fig. \ref{fig:S4}. It's evident that diagonal termination and fillet radius $R$ both have large effect on the effective moment of inertia, yielding an effective length $L_\t{eff} \approx L-w-2R(1+1/\sqrt2)$ (corroborated by modeshape simulations as in Fig. \ref{fig:S4}c). Sustituting into Eq.~\ref{eq:S_MOI_ideal} gives an approximate analytical form
\begin{equation}\label{eq:S_MOI_diag}
    I_\t{diag,eff} \approx \frac{\rho hw^3}{24}\left( L - w - 2R\left(1+\frac{1}{\sqrt2}\right) \right)
\end{equation}
for a diagonal ribbon, in agreement with finite element simulations using Eq.~\ref{eq:S_MOI}. We note that the sudden drop in $I_\t{diag,eff}$ for a ribbon with small fillets (green points in Fig \ref{fig:S4}d) can be attributed to large wrinkles in the modeshape, causing less mass to participate in the rotation (similar results were found in \cite{pratt2023nanoscale}). For the device used in the main text ($L = 7\;\t{mm},\;h = 90\;\t{nm},\; w=400\;\mu\t{m}$, $R=662\;\mu\t{m}$), the numerical and analytic models both give $I=2.8\;\t{fg}\;\t{m}^2$ to within 1.3$\%$.

%An interesting observation is how, by optimizing the nanoribbon for high $Q$, we also inadvertently lower the moment of inertia and further enhance the zero-point motion.

%We infer the $Q$ of the torsional mode from energy ringdown measurements. In the main text, we found a natural $Q=1.2\times10^8$ from an exponential fit in Fig 2c. To verify that photothermal effects could be ignored in that measurement, we also characterized the mode using a stroboscopic probe; shown in Fig \ref{fig:S3}. Ringdowns are initiated by gently tapping the side of the vacuum chamber. \color{red}Using this method, we find $Q=1.31\times10^8$---negligibly higher than what was reported in the main text.\color{black}

\color{black}
%\newpage
\bibliography{ref}